\documentclass[aps,prl,reprint,superscriptaddress,amsmath,amssymb,floatfix,nofootinbib,longbibliography]{revtex4-2}
\usepackage[T1]{fontenc}
\usepackage{lmodern}
\usepackage{bm,mathtools,graphicx,booktabs,microtype}
\usepackage{xcolor,hyperref}
\definecolor{linkblue}{HTML}{31576C}

\newif\ifshowedits
\showeditsfalse
\definecolor{editred}{HTML}{8B0000}
\DeclareRobustCommand{\rev}[1]{\ifshowedits\textcolor{editred}{#1}\else#1\fi}
\hypersetup{colorlinks=true,citecolor=linkblue,linkcolor=linkblue,urlcolor=linkblue,filecolor=linkblue,pdftitle={Nonlinearity-induced active cooling}}
\makeatletter
\let\frontmatter@footnote@produce\frontmatter@footnote@produce@footnote
\def\section{\@startsection{section}{1}{\z@}{1.7ex plus .5ex minus .2ex}{.8ex}{\normalfont\bfseries\raggedright}}
\def\subsection{\@startsection{subsection}{2}{\z@}{1.6ex plus .4ex}{.5ex}{\normalfont\bfseries\raggedright}}
\def\@hangfrom@section#1#2#3{\@hangfrom{#1#2}#3}
\def\@hangfroms@section#1#2{#1#2}
\makeatother
\newcommand{\kB}{k_{\mathrm B}}
\newcommand{\Tkin}{T_{\mathrm{kin}}}
\newcommand{\Tind}{T_{\mathrm{ind}}}
\newcommand{\dd}{\mathrm d}
\newcommand{\ii}{\mathrm i}
\newcommand{\avg}[1]{\left\langle #1\right\rangle}
\newcommand{\cC}{\mathcal C}
\newcommand{\cS}{\mathcal S}
\newcommand{\cD}{\mathcal D}

\begin{document}
\title{Nonlinearity-induced active cooling}
% ==== authors ====
\hypersetup{pdfauthor={Ruicheng Bao, Yijia Cheng, Jing-Bo Zeng, Mengkai Feng, and Zhonghuai Hou}}
\author{Ruicheng Bao}
\email{ruicheng@g.ecc.u-tokyo.ac.jp}
\affiliation{Department of Physics, Graduate School of Science, The University of Tokyo, Hongo, Bunkyo-ku, Tokyo 113-0033, Japan}
\author{Yijia Cheng}
\email{fengzhaqicyj@mail.ustc.edu.cn}
\affiliation{Department of Chemical Physics, University of Science and Technology of China, Hefei, Anhui 230026, China}
\author{Jing-Bo Zeng}
\affiliation{School of Physics, Peking University, Beijing 100871, China}
\author{Mengkai Feng}
\email{fengmk@ustc.edu.cn}
\affiliation{Lingang Laboratory, Shanghai 201306, China}
\author{Zhonghuai Hou}
\email{hzhlj@ustc.edu.cn}
\affiliation{Department of Chemical Physics, University of Science and Technology of China, Hefei, Anhui 230026, China}
\affiliation{Hefei National Research Center for Physical Sciences at the Microscale, University of Science and Technology of China, Hefei, Anhui 230026, China}
\date{December 12, 2026}
\begin{abstract}
Self-propelled particles stir their surroundings, so one expects a probe in an active bath of such particles to heat up. We prove that this intuition holds for linear dynamics but that nonlinear forces can overturn it. When a fixed structure breaks translation symmetry, the probe's fluctuations shift the bath between configurations that push it differently, and activity makes the resulting drag outweigh the random kicks that balance it in equilibrium. The result is autonomous active cooling: without feedback, the bath holds the probe below the solvent temperature by steadily pumping heat out through the same contact that ordinarily heats it. The mechanism is general, working with attractive or purely repulsive contacts, single or interacting swimmers with overdamped or inertial dynamics, and potentials or curvature as the fixed structure. %Additionally, we rigorously establish active cooling for a class of nonlinear systems.
\end{abstract}
\maketitle

Cooling an object below the temperature of its surroundings is one of the most basic tasks in thermodynamics. At the microscale, such cooling ordinarily relies on an externally supplied nonequilibrium drive, as in laser or feedback cooling~\cite{Phillips1998,Li2011,Gieseler2012}. Active matter, ubiquitous in the living world, provides an autonomous nonequilibrium drive by converting stored free energy into motion~\cite{Marchetti2013,Bechinger2016,teVrugt2026}, yet it is almost universally seen as a heat source. Bacteria, motor-driven filaments and synthetic swimmers stir their surroundings, and a passive tracer among them fluctuates far more than in pure solvent~\cite{WuLibchaber2000,Chen2007,Maggi2014,Argun2016}. These fluctuations are commonly summarized by an effective temperature above that of the solvent~\cite{Loi2008,Shea2022,Ye2020,Shea2024}, and active suspensions have served as the hot reservoir of a microscopic heat engine~\cite{Krishnamurthy2016}. The intuition is simple: self-propelled particles kick the tracer, and extra kicks mean extra heat. Moreover, self-propulsion can raise the particles' own kinetic temperature above that of the solvent, so we would naturally expect them to warm a probe on contact.

Can active matter nevertheless cool a probe below the temperature of its surrounding solvent, much as everyday appliances like refrigerators and air conditioners cool food or indoor air below ambient temperature? Several studies have reported cooling phenomena in active matter, yet these effects are relative and do not bring the temperature below that of the thermal environment. In motility-induced phase separation, the dense and dilute phases can heat by different amounts~\cite{Mandal2019,Hecht2022,HechtDong2024,Mayo2026}: particles inside a cluster can thus have a kinetic temperature roughly 1\% of that outside~\cite{Hecht2022}, yet remain warmer than the solvent. Colder species can damp a tethered tracer in hot--cold mixtures~\cite{Wang2021}, and dry friction slows active grains~\cite{Antonov2025}. (See Supplementary Information (SI), Sec.~1.4, for more on related work, including Refs.~\cite{Liu2026,Naik2006}.) Cooling a passive probe below the temperature of a shared thermal environment is fundamentally harder: heat must flow \emph{steadily} from the environment into the probe, and the active particles must continuously carry it away. When self-propulsion is switched off, the probe warms back up to the solvent temperature.

Here we prove that linear dynamics confirms the heating intuition and show that nonlinear forces can overturn it, allowing self-propelled particles to hold a probe below the solvent temperature. An external potential or the geometry in which the active particles move breaks translation symmetry. It provides an \emph{anchor}, a fixed structure against which a small probe displacement redistributes bath occupations. With a nonlinear contact, the configurations governing transitions can exert forces very different from the mean force within each state. Activity then allows the occupation shift to generate more drag than the bath's force fluctuations can balance. We derive a general criterion for this excess friction and give a constructive proof of refrigeration in the full nonlinear dynamics. Simulations independently confirm the effect. Even a single active colloid suffices, and the same principle works with purely repulsive contacts, interacting swimmers and finite swimmer inertia. Curvature alone can also anchor the bath without an external potential. %On a torus, cooling along the meridian can outweigh a warm azimuthal response and lower the probe's overall kinetic temperature below that of the solvent. 
Finally, a self-propelled probe runs hotter than the solvent in isolation, yet swimmers can hold its kinetic temperature below that of the solvent even when its propulsion is as strong and persistent as theirs.

\section{Steady-state cooling}
Here, cooling means that the probe's steady-state kinetic temperature lies below the solvent temperature. To model such autonomous refrigeration, consider a passive probe of position $\bm Q$, velocity $\bm V$ and mass $M$ held by a static trap $U_0$ in a solvent at temperature $T$. It couples through a pair potential $u$ to $N$ overdamped particles moving in a fixed potential $W$ under autonomous active forces $\bm a_i(t)$ (we treat interacting and inertial swimmers below). Their equations of motion are
\begin{align}
 M\dot{\bm V}&=-\Gamma\bm V-\nabla U_0(\bm Q)+\bm F_{\rm int}
             +\sqrt{2\Gamma\kB T}\,\bm\xi_0, \label{eq:probe}\\
 \zeta\dot{\bm x}_i&=-\nabla_{\bm x_i}[W(\bm x_i)+u(\bm x_i-\bm Q)]
             +\bm a_i+\sqrt{2\zeta\kB T}\,\bm\xi_i . \label{eq:bath}
\end{align}
Here $\dot{\bm Q}=\bm V$, $\bm F_{\rm int}=-\sum_i\nabla_{\bm Q} u(\bm x_i-\bm Q)$, and $\Gamma$ and $\zeta$ are the solvent frictions. The $\bm\xi_i$ are independent unit white noises. Each propulsion force follows its own internal dynamics, such as run-and-tumble (RTP) reversals, rotational diffusion or colored noise.

\begin{figure}[tbp]
\centering
\includegraphics[width=\columnwidth]{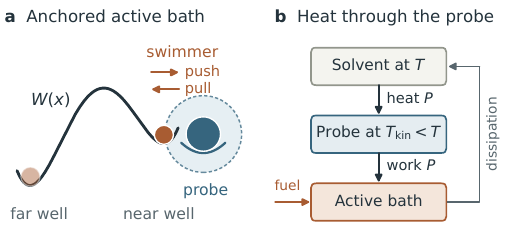}
\caption{\label{fig:concept}\textbf{An active particle extracts heat from a passive neighbour.}
\textbf{a}, The swimmer hops between the two wells of a fixed trap. Near the probe it pushes while running towards it and pulls while running away, held by the attractive contact shell (dashed).
\textbf{b}, At steady state the solvent supplies heat $P$ to the cooled probe, and the swimmer removes the same power by doing negative work on the probe. Fuel drives the swimmer, whose dissipation returns this heat to the solvent.}
\end{figure}

The kinetic temperature of the probe, $\kB\Tkin=M\avg{|\bm V|^2}/d$ in $d$ dimensions, obeys an exact steady-state energy balance (Methods)
\begin{equation}
 P\equiv\frac{d\Gamma\kB(T-\Tkin)}{M}=-\avg{\bm V\cdot\bm F_{\rm int}} .
 \label{eq:heat}
\end{equation}
Here $P$ is the rate at which the solvent supplies heat to the probe. At steady state, $\Tkin<T$ therefore signals genuine refrigeration. The solvent continuously feeds thermal energy into the probe, and the active bath pumps it away by doing negative average work (Fig.~\ref{fig:concept}b).

\section{Linear baths can only heat the probe}
Cooling requires both activity and nonlinearity. This holds for arbitrary probe and swimmer masses, even when bath particles interact (SI~2). \emph{Without activity}, the equilibrium Boltzmann distribution enforces $\Tkin=T$ for any conservative interactions, however nonlinear. \emph{In linear dynamics}, \rev{propulsion leaves the probe’s response to each thermal kick unchanged and adds an independent contribution to its velocity}. For one velocity component $V_{\alpha}$, this gives
\begin{equation}
 \avg{V_{\alpha}^2}=\frac{\kB T}{M}
 +\int_{-\infty}^{\infty}\frac{\dd\omega}{2\pi}\,
 G_{\alpha}(\omega)S_{\rm act}(\omega)G_{\alpha}(\omega)^\dagger\ge \frac{k_B T}{M}.
 \label{eq:linear}
\end{equation}
Here $G_{\alpha}$ maps active forces to probe velocity, and $S_{\rm act}$ is their positive-semidefinite spectral matrix. Activity therefore adds a nonnegative variance for any stable harmonic network, even with correlated propulsion. For identical swimmers with harmonic traps and contacts, even strongly nonlinear pair forces cancel from the center-of-mass equation and cannot cool a harmonic probe (SI~11.5).

\begin{figure*}[t]
\centering
\includegraphics[width=\textwidth]{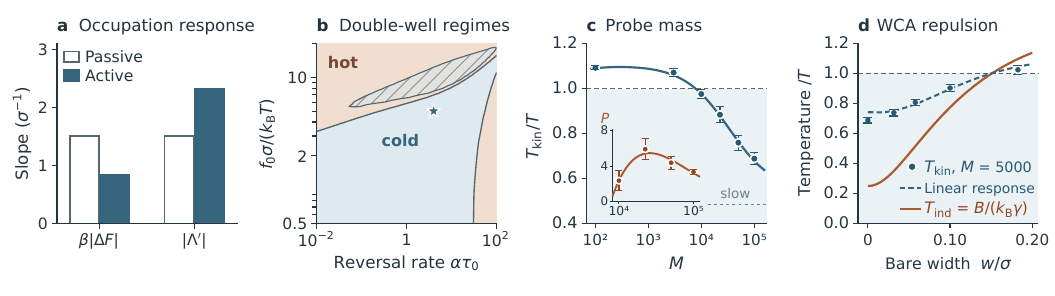}
\caption{\label{fig:energetic}\textbf{Energetic anchors cool with attractive or purely repulsive contacts.}
\textbf{a}, Magnitudes of the occupation sensitivity $\Lambda'$ and force contrast $\beta\Delta F$ in the double well, with and without propulsion.
\textbf{b}, Double-well response as the reversal rate and propulsion force vary. The star marks the reference bath. Hatching marks negative bath-induced friction ($\gamma<0$), bounded by the $\gamma=0$ contour.
\textbf{c}, $\Tkin/T$ versus $M$ at $K=400$ and $\Gamma=1$. Inset, solvent heat uptake power $P$ in units of $10^{-6}\kB T/\tau_0$ for $M\geq10^4$. Solid curves show the predictions of finite-frequency response theory to second order in probe displacement. The dotted line marks the local slow-probe limit.
\textbf{d}, WCA repulsion on offset tracks. The swimmer's track has bare width $w=\sqrt{\kB T/k_y}$. The brown curve gives $\Tind$ and the dashed curve predicts $\Tkin$ in linear response for one swimmer ($M=5000$, $K=50$, $\Gamma=1$). Circles in \textbf{c,d} show simulations with pointwise 95\% confidence intervals.}
\end{figure*}

\section{Excess friction drives cooling in nonlinear baths}
To build intuition for when cooling is possible, we consider a slow probe constrained to move along a single axis $\bm e$. In this limit, the probe barely moves over the relaxation time of the bath. The quantities below refer to motion along this axis. The centered force $f$ from one swimmer on the fixed probe has zero-frequency noise $B=\int_0^\infty\avg{f(t)f(0)}\,\dd t$. \rev{For probe velocity $V$, the mean force differs from its static value at the same position by $-\gamma V$ to first order, defining the induced friction $\gamma$.} For $\gamma>0$ their ratio defines the response temperature $\kB\Tind=B/\gamma$. For $N$ independent swimmers and a localized probe, we obtain
\begin{equation}
 \frac{\Tkin}{T}=\frac{\Gamma+N\beta B}{\Gamma+N\gamma},
 \qquad \beta=(\kB T)^{-1}.
 \label{eq:loading}
\end{equation}
At equilibrium the fluctuation--dissipation theorem fixes $B=\kB T\gamma$~\cite{Kubo1966}. Eq. \eqref{eq:loading} shows that the probe cools precisely when $T_{\rm ind}<T$ ($\gamma>\beta B$). Increasing the number of independent swimmers then brings $\Tkin$ closer to $\Tind$ as the induced drag overtakes the solvent drag (SI Fig.~S1).

\rev{A translation-invariant bath of $N$ swimmers confined relative to a slow probe cannot cool it. A small probe displacement $\delta Q$ simply translates the steady-state distribution, so each swimmer moves by $\delta Q$ on average. Since internal forces cancel and mean propulsion is unchanged, the probe must supply an impulse $\gamma_N\delta Q=N\zeta\delta Q$ against solvent drag, however the force relaxes.} The total induced friction $\gamma_N$ and noise $B_N$ thus satisfy (SI~2)
\begin{equation}
 \gamma_N=N\zeta,\quad
 B_N=\kB T\gamma_N+\tfrac12 S_{\rm prop}(0)\geq\kB T\gamma_N ,
 \label{eq:translation}
\end{equation}
where $S_{\rm prop}$ is the power spectrum of the total propulsive force along $\bm e$. Self-propulsion can thus add force fluctuations without increasing the drag. An anchor removes this obstruction. In flat space, the bath drift in the probe frame changes by $-\zeta^{-1}(\nabla\nabla W)\bm e$ per unit probe displacement. A harmonic trap, for example, anchors the swimmers even though its force vanishes at the trap center (SI~4).

To understand how $\gamma$ can exceed $\beta B$, we express $\gamma$ and $B$ in terms of bath correlations \mbox{(\hyperref[meth:response]{Methods})}. %In the slow-probe limit, these correlations can be evaluated with the probe held fixed. 
Let $p_s$ be the stationary distribution of bath positions and propulsion states for a probe held at a displacement $s$ from a fixed reference position. The score $\cS=\partial_s\ln p_s|_0$ measures how strongly each state's occupation responds. With the probe fixed at $s=0,$ we define $\cC(a,b)=\int_0^\infty\avg{a(t)b(0)}\,\dd t$. Response theory~\cite{Prost2009,Baiesi2009,MaesSteffenoni2015,PeiMaes2025} gives
\begin{align}
 B&=\cC(f,f),\qquad \gamma=\cC(f,\cS),\nonumber\\
 \Delta\gamma&\equiv\gamma-\beta B=\cC(f,\cS-\beta f).
 \label{eq:score}
\end{align}

Recall that a slow, localized probe cools exactly when the excess friction $\Delta\gamma>0$. To see where the extra drag comes from, we decompose the friction into entropic and frenetic parts, $\gamma=\gamma_{\rm ent}+\gamma_{\rm fren}$~\cite{Maes2014,PeiMaes2025}. The entropic part reflects how a probe displacement alters the entropy flux to the solvent. The frenetic part reflects how it alters the bath’s time-symmetric dynamical activity, including how often swimmers switch between states and how long they stay in each.

Cooling now reduces to a competition between the two contributions. 
Spontaneous force fluctuations determine $\gamma_{\rm ent}=\beta B/2$ (SI~3), so Eq.~\eqref{eq:score} gives $\Delta\gamma=\gamma_{\rm fren}-\gamma_{\rm ent}$. At $T$, balancing the bath's random kicks requires drag $\beta B=2\gamma_{\rm ent}$ (Eq.~\eqref{eq:loading}). Even far from equilibrium, the entropic term supplies exactly half of that drag. At equilibrium ($\cS=\beta f$), the frenetic term supplies the other half. When $\gamma_{\rm fren}>\gamma_{\rm ent}$, the total induced drag exceeds what is needed to balance the random kicks at $T$, and the probe cools below the solvent temperature.

Finally, we show analytically that $\gamma>\beta B$ for a single swimmer on a ring (SI~11.6). More generally, for a broad class of reciprocal interactions, we prove in SI 7 that $\gamma>\beta B$ guarantees cooling of a suitably tuned finite-mass probe in the full nonlinear dynamics. Our proof retains the full frequency dependence of the bath response for small probe displacements, avoiding the separation of timescales assumed in slow-probe theories~\cite{Maes2014,PeiMaes2025}.

\section{An active colloid cools its neighbour}
A single active colloid can generate this excess friction by hopping between %the 
two wells of a fixed optical trap~\cite{McCann1999,Berut2012,Takatori2016,Schmidt2021,Buttinoni2022} (Fig.~\ref{fig:concept}a). The swimmer moves along a line. A passive probe beyond the shallower well interacts with the swimmer through a Lennard-Jones (LJ) potential~\cite{Jones1924}. The contact diameter $\sigma$ sets the diffusion time $\tau_0=\zeta\sigma^2/(\kB T)$. The swimmer reverses its propulsion force $\pm f_0$ at rate $\alpha$.

\rev{To explain the excess drag, we focus on hopping between wells, the slowest %relaxation 
process. We treat each well as a single state, labelled 0 (far) or 1 (near). Let $p_i$ be the probability of occupying well $i$ and $F_i$ the mean force on the probe while the swimmer is there. Eq.~\eqref{eq:score} gives \mbox{(\hyperref[meth:routes]{Methods})}}
\begin{equation}
 \frac{\Tind}{T}\simeq\frac{\beta\Delta F}{\Lambda'},\quad
 \Delta F=F_1-F_0,\quad \Lambda'=\frac{\dd}{\dd Q}\ln\frac{p_1}{p_0}.
 \label{eq:twostate}
\end{equation}
\rev{At equilibrium $\Lambda'=\beta\Delta F$ for any contact potential.}

\rev{For a linear spring, the signed force on the probe increases monotonically on approach. Both run directions contribute with the same sign to $\Delta F$. In contrast, the LJ force falls from $F_0=0$ as the attraction strengthens, then rises and becomes repulsive. In the near well, inward runs favor shorter separations and outward runs larger ones. The mean push and pull partly cancel, reducing $|\Delta F|$ and the noise from hopping, $B\propto(\Delta F)^2$ \mbox{(\hyperref[meth:routes]{Methods})}.}

\rev{Despite the small force contrast, the ratio of mean residence times $p_1/p_0$ responds strongly to probe displacement. The swimmer tends to pull as it heads towards the barrier. Moving the probe away from the trap raises the energy of these pulling configurations relative to the barrier, which lies outside the contact range. This shortens near-well visits but barely affects far-well visits.}

\rev{Indeed, Fig.~\ref{fig:energetic}a shows that propulsion reduces $|\Delta F|$ while increasing $|\Lambda'|$, giving $\Lambda'<\beta\Delta F<0$. As the probe moves away, the near-well occupation lags behind its declining steady-state value, strengthening the backward pull. The induced drag $\gamma\propto\Delta F\Lambda'$ then exceeds $\beta B$ \mbox{(\hyperref[meth:routes]{Methods})}.}
\rev{Eq.~\eqref{eq:twostate} gives $\Tind/T=0.36$, close to the full response of $0.38$.} \rev{In this class of overdamped single-file models, even a nonlinear contact cannot cool a slow, localized probe if its force is monotonic (SI~10.2).}

\rev{With a constant force in place of the trap, the swimmer’s steady distribution simply shifts with the probe. Propulsion then adds noise without extra drag, restoring heating. With the trap, the cold response spans a broad range of reversal rates and propulsion forces (Fig.~\ref{fig:energetic}b), probe positions and attraction strengths (SI Fig.~S2).}

Changing the probe mass alone reverses the heat current (Fig.~\ref{fig:energetic}c). In simulations, the same swimmer heats a light probe to $1.09T$ and cools a heavy one to $0.69T$ \mbox{(\hyperref[meth:numerics]{Methods})}. In the latter case the solvent supplies heat and the swimmer removes it at the same rate within uncertainty. Without propulsion both temperatures agree with $T$ (SI Table~S8). The slow-probe limit in Eq.~\eqref{eq:loading} is independent of mass. To understand this reversal theoretically, we go beyond that limit \mbox{(\hyperref[meth:spectrum]{Methods})}. For small probe displacements, the bath’s force spectrum and frequency-dependent friction give an independent quantitative prediction. Increasing the probe mass shifts the resonance peak in the velocity response into the low-frequency cold band, where the swimmer's drag outweighs its force fluctuations. Increasing the mass further can lower the temperature even as the rate of heat extraction falls. At large $M$ the local theory approaches the slow-probe limit and $P$ falls as $1/M$. Expanding the joint dynamics to second order in probe displacement captures both $\Tkin$ and $P$ at all six masses (SI Fig.~S9a,b).

Purely repulsive contacts, common among active colloids~\cite{Buttinoni2013}, can also cool the probe. \rev{On offset tracks, the Weeks--Chandler--Andersen (WCA) repulsion~\cite{Weeks1971} evades the single-file bound. Its axial component peaks before closest approach, vanishes there and then reverses. Only one escape barrier lies within reach, so probe motion again shifts occupations strongly despite a small force contrast (SI~10.3 and~10.6).} \rev{The probe cools to $0.69T$ on a rigid offset track ($w=0$) and to $0.90T$ when the swimmer's transverse thermal width is $w=0.1\sigma$} (Fig.~\ref{fig:energetic}d and SI Table~S12). At $w=0$, solvent drag and weaker swimmer drag near resonance keep $\Tkin$ above $\Tind$.

The same mechanism can produce much deeper cooling on a patterned ring. A small probe displacement raises the barrier along one route between the wells and lowers it along the other. In simulations, a single swimmer cools the probe to $(0.063\pm0.005)T$ (SI~9.6 and Fig.~S16).

Cooling also persists when swimmers repel one another and their forces become correlated. For interacting swimmers, Eq.~\eqref{eq:score} holds with $f$ the \rev{centered} \emph{total} force and $p_s$ the joint bath distribution, retaining all cross-particle correlations (SI~11.1). For the ring model in SI~11.6, we prove that cooling persists for any fixed finite number of swimmers with sufficiently weak, smooth pair interactions. In simulations, even $200$ weakly repelling swimmers on parallel double-well tracks cool a shared probe below the solvent temperature (SI Fig.~S7).

\begin{figure}[tbp]
\centering
\includegraphics[width=\columnwidth]{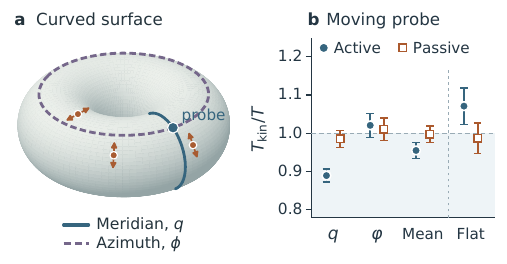}
\caption{\label{fig:geometric}\textbf{Curvature can anchor the bath.} \textbf{a}, A swimmer reverses along meridians and diffuses in both directions. The probe moves on the same surface. \textbf{b}, Kinetic temperatures along the meridian ($q$) and azimuth ($\phi$), their mean and the mean on a flat product of circles. Bars give 95\% confidence intervals over 24 torus or 12 flat trajectories per condition. In the text, $\pm$ denotes one standard error.}
\end{figure}

\section{\rev{Curvature as an anchor for cooling}}
On a torus, curvature can anchor the swimmer without an external potential ($W=0$). \rev{The swimmer reverses along meridians (Fig.~\ref{fig:geometric}a). Its interaction with the probe combines short-range attraction and longer-range repulsion, as in colloidal suspensions}~\cite{Campbell2005}. A meridional displacement changes the local circumference, the azimuthal mobility and the distances between the probe and nearby swimmers. A common rotation about the axis preserves all three.

The meridional and azimuthal response temperatures lie below and slightly above $T$, respectively. Free to move in both directions, the probe reaches a mean kinetic temperature of $0.955T$ and draws heat from the solvent (Fig.~\ref{fig:geometric}b). On a flat surface of the same topology the swimmer heats the probe to $1.071T$ (SI~12.7).

\section{Swimmer inertia can strengthen cooling}
\rev{Moderate swimmer inertia makes the well occupations more sensitive to probe motion and reduces the force contrast.} \rev{For the same heavy probe ($M=10^5$) that reaches $0.69T$ in Fig.~\ref{fig:energetic}c, simulations with swimmer mass $m=0.1$ give $\Tkin=(0.61\pm0.04)T$ and a swimmer temperature of $T_{\mathrm a}=m\avg{v^2}/\kB=1.42T$} (SI Fig.~S11). %A single autonomous swimmer that cools a probe must itself run hotter than the solvent, because it dissipates both its propulsion power and the heat drawn from the probe. 
\rev{Changing the swimmer mass alone reverses the energy current between swimmer and probe even though the swimmer remains hotter (SI Table~S24).} 
\rev{The swimmer must dissipate both its propulsion power and the extracted heat, so $T_{\mathrm a}>T$ during cooling}. In one dimension the stationary energy and entropy balances give
\begin{equation}
 \Tkin<T<T_{\mathrm a},\qquad
 \frac{\Gamma}{M}\frac{T}{\Tkin}+\frac{\zeta}{m}\frac{T}{T_{\mathrm a}}
 \leq\frac{\Gamma}{M}+\frac{\zeta}{m}.
 \label{eq:inertial-ordering}
\end{equation}
At fixed $M$, $\Gamma$ and $\zeta$, any cooling depth $1-\Tkin/T$ vanishes at least as fast as $1/m$ for large $m$. In an array of $100$ weakly repelling swimmers, increasing only the probe mass by a factor of $16$ shifts the resonance to lower frequencies and cools the probe to $(0.41\pm0.04)T$ (SI~17.3 and Fig.~S15a). \rev{An inertial swimmer can cool the probe even with %strictly 
monotonic forces, in contrast to the overdamped LJ and WCA examples above. Just below the swimmer’s resonance, simulations give $\Tkin\simeq0.24T$ (SI~17.7).}

\section{Cooling an active probe}
In the double well, swimmers can even cool a self-propelled probe below $T$ by removing both solvent heat and the energy supplied by the probe's own propulsion (SI Fig.~S14). On~a~ring, we prove that a single overdamped swimmer can cool a probe even when both have the same propulsion strength and persistence time (SI~17.6).

\section{Reentrant heating or cooling at long persistence}
\begin{figure}[htbp]
\centering
\includegraphics[width=\columnwidth]{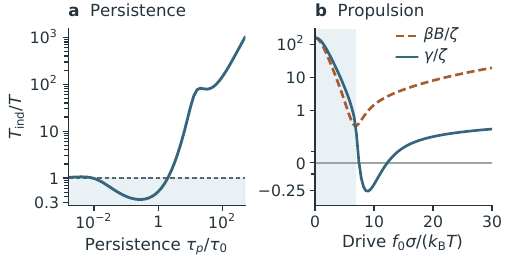}
\caption{\label{fig:limits}\textbf{Reentrant heating in the double well.}
\textbf{a}, Zero-frequency response temperature $\Tind$ versus persistence time $\tau_p=(2\alpha)^{-1}$ at fixed propulsion $f_0=5$ in reduced units. \textbf{b}, Noise $\beta B$ and drag $\gamma$ versus propulsion at $\alpha=4$. As propulsion increases, the drag falls below the noise before becoming negative over a finite interval. Blue shading marks cooling ($\gamma>\beta B$) in both panels.}
\end{figure}

At fixed propulsion strength, the double-well bath cools a slow, localized probe only at intermediate persistence (Fig.~\ref{fig:limits}a). When the swimmer switches direction rapidly, its propulsion nearly averages out and the probe warms slightly. At intermediate persistence, the swimmer tends to enter and leave
the near well in opposite directions, making its occupation particularly sensitive to probe displacement. The response temperature $\Tind$ falls as low as $0.35T$. At long persistence, heating returns. \rev{The slowest process is now switching between the two swimming directions. Their mean forces on the probe differ, but their probabilities are independent of probe position ($\Delta F\neq0$ and $\Lambda'=0$ in the notation of Eq.~\eqref{eq:twostate}). Thus $B$ grows linearly with persistence time while $\gamma$ stays finite} (SI~13). Increasing the propulsion force at fixed persistence also ends cooling, even before the induced drag turns negative (Fig.~\ref{fig:limits}b)~\cite{Granek2022,Kim2024,PeiMaes2025,PeiMaes2026}. In the ring model of SI~11.6, the two run directions exert the same mean force at the reference position, and $T_{\rm ind}<T$ at arbitrarily long persistence.

Remarkably, faster swimming can restore cooling on a torus. At high speeds, the swimmer repeatedly circles a meridian at nearly fixed azimuth. The noise in Eq.~\eqref{eq:score} reflects fluctuations of the force averaged uniformly over each circuit. The drag also depends on the azimuthal occupation response, which weights the same force more heavily on the inner side, where angular mobility is higher. This keeps the meridional response cold in the high-speed limit (SI~13.3 and Fig.~S8d).

\section{Experimental proposals}
To test cooling in the double well (Fig.~\ref{fig:energetic}), we propose coupling a bead in water to a low-loss torsion pendulum, adding inertia without a larger bead's extra drag. In bacterial suspensions, low-frequency tracer fluctuations increased more than drag~\cite{Chen2007,Maggi2017,Seyforth2022} (SI~15.1). We seek the opposite imbalance by measuring force noise on a fixed bead and drag as we oscillate it through a small distance~\cite{BurkholderBrady2020,HaradaSasa2005}. \rev{At $90\,$mHz, linear response predicts about a month of recording with propulsion on and another with it off to resolve the drop in angular velocity variance} (SI~15.3). \rev{A faster proof of concept would couple the same pendulum to one swimmer circulating on a patterned ring. Simulations predict a mode temperature near $0.5T$, resolvable in under a day} (SI~15.6).

Beyond the proof of concept, a more practical goal is to cool an ordinary, unmodified bead directly. For a single swimmer, the %fractional 
drop $c\equiv1-\Tkin/T$ obeys $c^2/(1-c)\leq M v_{\rm rms}^2/(4d\Gamma D)$, where $D$ is the swimmer's thermal diffusivity, \rev{$v_{\rm rms}=\sqrt{\avg{|\bm a/\zeta|^2}}$ its root-mean-square propulsion speed} and $d$ the number of probe components measured (\hyperref[meth:bead]{Methods}). At fixed diameter, a denser bead gains inertia without increasing its Stokes drag. At the %free
speed of $204\,\mu{\rm m/s}$ reported for Janus colloids~\cite{Madden2022}, an RTP swimmer on a patterned track cools a $20\,\mu$m bead of tungsten density by $3.5\%$ along one axis in simulations. \rev{The drop is $1.7\%$ if the swimming direction diffuses in the plane. In both cases the contact force repeats every $50\,$nm along the track} (SI~15.5).

Faster swimmers could cool the bead further, but increasing speed alone can restore heating (Fig.~\ref{fig:limits}b). We therefore shorten the spatial periods of the trap and contact force. The swimmer then responds faster to bead motion, broadening the cold band and raising the upper bound on cooling power (\hyperref[meth:spectrum]{Methods}). With a stiffer trap and stronger contact modulated over $11\,$nm, simulations predict a drop of up to $27\%$ (SI~15.5 and Table~S21).

In gas-phase simulations, a telegraph force applied to one charged bead in a double well cools its neighbour by $4\%$ along the track (SI~15.7). In an electrical analogue, a Josephson junction driven by a telegraph current couples to an $LC$ resonator~\cite{Banszerus2025,Vinante2005}. For slow reversals at a drive amplitude of $7.55\,$nA, we predict a mode temperature of $0.40T$, measurable through the capacitor voltage variance (SI~16 and Fig.~S15b).

\section{Conclusion}
We have shown how active matter can serve as an autonomous refrigerator, keeping probe particles colder than their surroundings. Across a wide range of interactions, geometries and dynamical regimes, the same physical mechanism underlies cooling. Together, nonlinearity and an anchor allow the active bath to exert more drag on a moving probe than its random kicks can balance. This excess friction sustains cooling without feedback. %When can an effective temperature predict which way energy flows between an active particle and a probe? %Experiments could test the counterintuitive prediction that switching off activity warms the probe.

\label{body:end}
% ==== Methods ====
\section*{Methods}

\subsection*{Double-well model and units}
In our reference bath (Fig.~\ref{fig:concept}a), a single RTP
swimmer moves in the tilted double well
$W(x)=E_b[(x/\ell)^2-1]^2+\Delta x/(2\ell)$ to the left of the probe.
At separation $r=Q-x$ the force-shifted \rev{LJ} potential is
$u(r)=v(r)-v(r_c)-(r-r_c)v'(r_c)$ below $r_c=2.5\sigma$ and zero above,
where $v(r)=4\varepsilon[(\sigma/r)^{12}-(\sigma/r)^6]$. The repulsive core
prevents passage. The reference probe position is $Q_0=\ell+\delta$.
In units of length $\sigma$, energy $\kB T$ and time
$\tau_0=\zeta\sigma^2/(\kB T)$, we set $E_b=9$, $\ell=1.5$, $\Delta=5$,
$\delta=1.2$ and $\varepsilon=3$. Mass is measured in units of $\zeta\tau_0$.
The propulsion force switches between $\pm f_0$ at rate $\alpha$.
For the mass scan in Fig.~\ref{fig:energetic}c we fix $f_0=5$ and
$\alpha=4$ (star in Fig.~\ref{fig:energetic}b). In Fig.~\ref{fig:limits}
we vary one of these parameters at a time. We use the same propulsion force autocorrelation
$f_0^2e^{-2\alpha|t|}$ for RTP, active Brownian and
active Ornstein--Uhlenbeck swimmers
(SI~1 and~8.5).

\subsection*{Energy balance}\label{meth:no-go}
The heat balance in Eq.~\eqref{eq:heat} follows from It\^o's formula for
the kinetic energy of a passive probe,
\begin{align}
 \frac{\dd}{\dd t}\avg{M|\bm V|^2/2}
   ={}&-\Gamma\avg{|\bm V|^2}+d\Gamma\kB T/M \nonumber\\
     &-\avg{\bm V\cdot\nabla U_0}+\avg{\bm V\cdot\bm F_{\rm int}} .
\end{align}
In a steady state the kinetic energy and the trap energy have constant means.
The first two terms therefore give the solvent heat input, which balances
the power removed by the contact (Fig.~\ref{fig:concept}b)~\cite{Sekimoto2010,Seifert2012}.
On a surface the same balance holds with the metric inner product
(SI~1).

% Without propulsion the Gibbs distribution gives equipartition for any conservative interactions. In a stable linear system the velocity responses
% to thermal noise and independent additive propulsion have zero cross-covariance.
% The active contribution in Eq.~\eqref{eq:linear} is therefore non-negative
% for any probe and swimmer masses. \rev{For Eq.~\eqref{eq:translation}, take swimmers in flat space with the same constant friction $\zeta$ and translation-invariant interactions. Any external force on them must be constant. Internal forces cancel when we sum the swimmer equations. Suppose the swimmers follow the probe on average when we pull it slowly at constant velocity. With the probe fixed, assume that the variance of their friction-weighted total relative displacement grows more slowly than time. Relative motion then contributes neither steady drag nor zero-frequency noise}
% (SI~2 and~17).

% \rev{An anchor changes the forces or geometry experienced by swimmers even when they move with the probe. On the torus in Fig.~\ref{fig:geometric}a, the number of states per unit meridional arclength $s$ is proportional to the local circumference $2\pi R(s)$, where $R$ is the distance to the axis.} This gives the passive entropic potential $-\kB T\ln R$ for
% an azimuthally uniform energy~\cite{Zwanzig1992,RegueraRubi2001}.
% The angular mobility also varies as $R^{-2}$. Both factors enter the
% active response, along with the dependence of the contact energy on
% the \rev{straight-line distance between the particles in three dimensions} (SI~4
% and~12).

\subsection*{Force fluctuations and drag}\label{meth:response}
To derive Eq.~\eqref{eq:score}, consider a probe held at displacement
$s$. Write $L_s$ for the backward bath
generator, $p_s$ for its stationary density, $F$ for the total force
along the displacement and $f=F-\avg F$. The solution of $-L_s I=f$,
$\avg I=0$, is the time integral of the expected future \rev{centered} force
conditional on the current bath state. Integrating the force correlation gives
$B_N=\avg{If}$. For slow motion the density is $p_s+\dot s\,r$ to first
order, where $L_s^\dagger r=\partial_s p_s$ and $\int r=0$. The lag in
the force is $\dot s\int fr=-\dot s\avg{I\,\partial_s\ln p_s}$, so
$\gamma_N=\avg{I\cS}$~\cite{Agarwal1972,Prost2009,Baiesi2009,MaesSteffenoni2015,Maes2020}.
In equilibrium $\cS=\beta f$ and $B_N=\kB T\gamma_N$.
SI~6 shows how to bound $\gamma_N-\beta B_N$ from below using an approximate solution for $I$ and its residual.

For independent identical swimmers, $B_N=NB$ and $\gamma_N=N\gamma$.
With interactions the joint density and total force retain correlations
between different swimmers. For a slow, localized probe with positive
stiffness and total drag, Eq.~\eqref{eq:loading} takes the general form
$\Tkin/T=(\Gamma+\beta B_N)/(\Gamma+\gamma_N)$
(SI~3 and~11).
{Eq.~\eqref{eq:loading} applies when the bath noise and drag stay close to their zero-frequency values over the frequencies sampled by the probe and vary little over its typical displacements.}

\subsection*{Two-state approximation for the double well}\label{meth:routes}
For Fig.~\ref{fig:energetic}a we separate the near well (state 1) from the far well (state 0) at the barrier of $W$. At the reference position $Q_0=\ell+\delta$, we sum the stationary probabilities within each well to obtain $p_i$ and average the force there to obtain $F_i$. A centered difference of $\ln(p_1/p_0)$ at $Q_0\pm10^{-4}\sigma$ gives $\Lambda'$ (SI~5.5 and~8.3).

Let $n(t)=0,1$ denote the well occupied by the swimmer. Each hop changes the force by $|\Delta F|$, so the centered force is $f(t)=\Delta F[n(t)-p_1]$. For transition rates $k_{01}$ and $k_{10}$, the occupation autocorrelation is $\avg{[n(t)-p_1][n(0)-p_1]}=p_0p_1 e^{-k_\Sigma t}$ for $t\geq0$, where $k_\Sigma=k_{01}+k_{10}$. Integrating the force autocorrelation gives $B=p_0p_1(\Delta F)^2/k_\Sigma$. The same relaxation time determines the induced drag. During slow probe motion the near-well occupation differs from its instantaneous stationary value by $-\dot Q\,p_1'/k_\Sigma$ to first order, where primes denote $\partial_Q$. Multiplying this lag by $\Delta F$ gives the additional force $-\gamma\dot Q$. Since $p_1'=p_0p_1\Lambda'$, we obtain $\gamma=p_0p_1\Delta F\Lambda'/k_\Sigma$. The common factor $p_0p_1/k_\Sigma$ cancels in $B/\gamma$, giving Eq.~\eqref{eq:twostate}.

At equilibrium, a small probe displacement $\delta Q$ reweights each configuration by the Boltzmann factor $w(x)\propto\exp[\beta F(x)\delta Q]$ to first order, where $F(x)=-\partial_Q u(Q-x)$ is the force on the probe. With the boundary between wells fixed, averaging this factor in each well gives $\Lambda'=\beta\Delta F$ for any contact potential. With propulsion, the same reweighting generally fails to restore stationarity. Indeed, in Fig.~\ref{fig:energetic}a, propulsion weakens the force contrast but enhances the response of the residence-time ratio.

To determine whether this enhanced response comes from entry into the near well or escape, we match $k_\Sigma$ to the slowest nonzero bath relaxation rate at each fixed $Q$ and set $k_{01}=p_1k_\Sigma$, $k_{10}=p_0k_\Sigma$. The mean residence times in the near and far wells are $1/k_{10}$ and $1/k_{01}$, respectively. Their ratio is $p_1/p_0=k_{01}/k_{10}$, so $\Lambda'=\partial_Q\ln(k_{01}/k_{10})$. Moving the probe away from the trap favors escape even at equilibrium. At $Q_0$, propulsion strengthens this response, while the entry rate remains nearly insensitive to probe displacement (SI~8.3).

\subsection*{\rev{How probe mass affects heat flow}}\label{meth:spectrum}
\rev{To understand the heat-current reversal in Fig.~\ref{fig:energetic}c, we calculate the probe response at each frequency. This response gives the dashed curve in Fig.~\ref{fig:energetic}d and bounds the cooling power. For a stable harmonic load localized near $Q_0$, let $S_{F,N}$ be the two-sided power spectrum of the total force fluctuations at fixed probe position and $\widetilde\gamma_N$ the one-sided Fourier transform of the causal drag kernel. Its real part gives the dissipative drag, which we extract from the force component opposing the probe velocity during small sinusoidal oscillations~\cite{Maggi2017,BurkholderBrady2020,Seyforth2022}.}
The static force slope sets $K_{\rm eff}=K-\partial_Q\avg F$. In linear response
\rev{the complex displacement per unit oscillatory force defines the susceptibility}
$\chi=[K_{\rm eff}-M\omega^2-\ii\omega(\Gamma+\widetilde\gamma_N)]^{-1}$.
\rev{Weighting the excess force noise at each frequency by the squared velocity response $\omega^2|\chi|^2$ gives}
\begin{equation}
 \Tkin-T=\frac{M}{\kB}\int_{-\infty}^{\infty}\frac{\dd\omega}{2\pi}\,
 \omega^2|\chi|^2\cD_N(\omega),
\end{equation}
where $\cD_N=S_{F,N}-2\kB T\,\mathrm{Re}\,\widetilde\gamma_N$. This expression gives the dashed curve in Fig.~\ref{fig:energetic}d. Folding the integral onto the positive frequency axis, we obtain
cooling contributions from the band
$\mathcal C=\{\omega>0:\cD_N(\omega)<0\}$. There
$g=\mathrm{Re}\,\widetilde\gamma_N>0$ and
the transmission obeys
$4\Gamma g\omega^2|\chi|^2\leq4\Gamma g/(\Gamma+g)^2\leq1$.
Thus the scalar heat current satisfies
$P\leq\kB T|\mathcal C|/(2\pi)$~\cite{DharRoy2006}.
SI~14.3 extends this bound to a solvent with memory.

If the force covariance and drag kernel are both proportional to
$e^{-kt}$ for $t>0$, $\cD_N(\omega)$ cannot change sign with frequency
(SI~14.4).
A single cold mode therefore cannot account for the heat-current
reversal in Fig.~\ref{fig:energetic}c. For the solid curves in Fig.~\ref{fig:energetic}c, we use the joint stationary dynamics to calculate $\Tkin$ through second order in $K^{-1/2}$ at the bare frequency $\sqrt{K/M}$ for each mass (SI~14.6). In both approaches
$P=\Gamma\kB T A(M)/M$ with $A=1-\Tkin/T$.
At maximum power $M A'(M)=A(M)$. \rev{Beyond this maximum, a heavier probe can reach a lower temperature while absorbing less heat from the solvent per unit time} (SI~14.5
and~14.6).

\subsection*{How propulsion limits bead cooling}\label{meth:bead}
The bound on the temperature drop $c$ in \emph{Experimental proposals} applies at any probe mass to one swimmer with autonomous additive propulsion, constant frictions, independent thermal noises and static reciprocal interactions. Completing the square in the steady relative entropy balance bounds the dissipation associated with the probe velocity by $v_{\rm rms}^2/(4D)$, \rev{where $v_{\rm rms}$ measures propulsion in the absence of a load and $D=\kB T/\zeta$}. The velocity variance gives a lower bound $d\Gamma c^2/[M(1-c)]$ on the same quantity (SI~15.4).

\rev{To see how bead choice affects the bound, consider a sphere of diameter} $b$ and density $\rho_p$ in an unbounded incompressible liquid of density $\rho_f$ and \rev{viscosity $\eta$. Including added mass gives} $M/\Gamma=(\rho_p+\rho_f/2)b^2/(18\eta)$~\cite{Kheifets2014}. \rev{For fixed shapes, densities and temperature with no slip, both $\Gamma$ and $\zeta$ scale with $\eta$. Thus $\Gamma$ and $D$ vary inversely, leaving $M/(\Gamma D)$ unchanged. Viscosity can still change the propulsion speed}~\cite{Chatterjee2018} and the cold band.

\subsection*{\rev{Bath response and probe simulations}}\label{meth:numerics}
\rev{We calculate the bath response with the probe fixed and test cooling in independent simulations of a moving probe. For Figs.~\ref{fig:energetic}b and~\ref{fig:limits}, we divide space into cells. Neighbouring cells $i$ and $j$ share a face of area $A_{ij}$. Their centers $\bm x_i$ and $\bm x_j$ are separated by $d_{ij}$. For cell volume $V_i$ and diffusivity $D$, the square-root rule gives the jump rate}
\begin{equation}
 k_{i\to j}=\frac{D A_{ij}}{V_i d_{ij}}
 \exp\!\left[-\frac{E_j-E_i-\bm a\cdot(\bm x_j-\bm x_i)}
                        {2\kB T}\right].
 \label{eq:link-rate}
\end{equation}
Here $E_i$ is the potential energy at the cell \rev{center} and $\bm a$ the
propulsion force. \rev{The prefactor describes diffusion across the shared face. We subtract the propulsion work from the energy change and split the difference symmetrically between forward and backward rates.} With propulsion off, detailed balance holds for
cell probabilities proportional to $V_i e^{-\beta E_i}$.
\rev{We use the stationary probabilities and their displacement derivatives to compute the spectra from the bath generator.} Halving the double-well
mesh spacing from $0.0025\sigma$ changes $\Tind/T$ by less than
$10^{-5}$ (SI Table~S3).
\rev{We use a second discretization for the linear response to probe displacement in SI Fig.~S9a,b (SI~14.5).}
For inertial swimmers (SI Fig.~S11),
we expand the Kramers equation at fixed probe position in Hermite modes of velocity
(SI~17.2).

For Fig.~\ref{fig:energetic}c we evaluate forces at both endpoints of each step,
advance the swimmer by stochastic Heun substeps with the probe at its
midpoint and integrate the probe thermostat exactly. On each trajectory
we measure $\Tkin$ from the mean squared velocity, $P$ from thermostat
energy increments and contact work from each impulse times the mean
velocity across it. We fix $K=400$, $\Gamma=1$ and the trap \rev{center} at
$2.7+0.11480/400$ in reduced units. We use 128 independent active runs per mass,
with 1,024 at $M=3000$ and 512 at $M=10^4$. Separate on/off comparisons
use matched seeds (SI~8.11).

On the torus, thermal diffusion follows the Laplace--Beltrami
operator~\cite{CastroVillarreal2014,Fily2016,Nemeth2025}.
We obtain the directional temperatures in Fig.~\ref{fig:geometric}b
from the mean squares of the probe velocities $a\dot X$ and $R(X)\dot\Phi$,
where $X$ and $\Phi$ are the meridional and azimuthal angles, $a$ is
the minor radius and $R(X)$ the instantaneous distance to the axis.
The probe evolves in canonical momenta, with the same solvent drag in
both tangent directions. The change in total kinetic energy during each
thermostat update gives the solvent heat input (SI~12.7).

For the offset tracks in Fig.~\ref{fig:energetic}d, the \rev{WCA}
repulsion~\cite{Weeks1971} acts along the line joining the particles.
The probe moves axially. A transverse spring of stiffness $k_y$ confines the swimmer
(SI~10.3 and SI~18.3).
For the four swimmers on a ring (SI Fig.~S6a),
we include every pair force in the trajectories. We calculate their response at fixed probe position
with a joint generator that groups configurations related by particle
permutations
(SI~11).

\subsection*{Data availability}
The data supporting the findings of this study are available from the corresponding authors upon reasonable request.

\subsection*{Code availability}
The code used for the numerical calculations, simulations and data analysis is available from the corresponding authors upon reasonable request.

\subsection*{Acknowledgements}
R. B. is grateful to Ji-hui Pei for fruitful discussions. R. B. was supported by JSPS KAKENHI Grant No.
25KJ0766. Z. H. was supported by MOST-NSFC
(2022YFA1303100 and 22533005) and the Fundamental and
Interdisciplinary Disciplines Breakthrough Plan of the Ministry
of Education of China (JYB2025XDXM505).

\subsection*{Author contributions}
R.~B. designed, performed and led the research. R.~B. and Z.~H. contributed to
its conceptualization. Y.~C. first formulated the idea in a linear model.
M.~F. first established a no-go result for cooling with linearized interactions.
J.-B.~Z. offered suggestions on details of the theoretical analysis.
R.~B. wrote the paper. All authors discussed the results and suggested revisions.

\subsection*{Disclosure of AI use}
The authors used ChatGPT (OpenAI) and Claude (Anthropic) to assist with model exploration, theoretical derivations, numerical simulations and manuscript preparation. The authors take responsibility for the scientific content and conclusions. Further details of AI use are provided in the Supplementary Information.

\subsection*{Competing interests}
The authors declare no competing interests.
\bibliographystyle{apsrev4-2}
\bibliography{bead}
\end{document}